\documentclass[fleqn]{jaes}

\jyear{2026}
\jmonth{November, Not Accepted}

\usepackage{amsmath}
\usepackage{bm}
\usepackage{siunitx}

\usepackage[capitalise]{cleveref}
  \crefformat{section}{\textsc{Sec.~#2#1#3}}
  \Crefformat{section}{\textsc{Sec.~#2#1#3}}
  \crefformat{figure}{{Fig.~#2#1#3}}
  \Crefformat{figure}{{Fig.~#2#1#3}}
  \crefformat{table}{{Table~#2#1#3}}
  \Crefformat{table}{{Table~#2#1#3}}

\begin{document}

\title{Perceptually-Driven Tuning of the Open Binaural Renderer \thanks{To whom correspondence should be addressed: e-mail: k.sochaczewska@york.ac.uk}}

\markboth{Sochaczewska et al}{Perceptually-Driven Tuning of the Open Binaural Renderer}

\authorgroup{
\author{Katarzyna Sochaczewska\textsuperscript{1}},
\role{AES Member},
\author{Tomasz Rudzki\textsuperscript{1}},
\role{AES Member},
\author{Luca Resti\textsuperscript{1}},
\role{AES Student Member},
\author{Jan Skoglund\textsuperscript{2}},
\role{AES Member},
\author{Felicia Lim\textsuperscript{2}},
\role{AES Member},
\author{Jani Huoponen\textsuperscript{2}},
\role{AES Member},
AND \author{Gavin Kearney\textsuperscript{1}},
\role{AES Member}
\email{(k.sochaczewska@york.ac.uk)}
\affil {\textsuperscript{1} AudioLab, University of York, York, United Kingdom \\ \textsuperscript{2} Google LLC}
}

\abstract{
This paper presents a methodology for extensive evaluation and tuning of the Open Binaural Renderer (OBR) library,
developed for Eclipsa Audio, a spatial audio container based on the Immersive Audio Model and Format (IAMF) specification. 
This evaluation informs the iterative refinement of the renderer, leading to the creation of binaural filter profiles and improvements in spatial and timbral fidelity. The study focuses on channel-based audio content in a 7.1.4 loudspeaker layout. The study follows an extended three-stage evaluation. A pilot study gathered Overall Listening Experience (OLE) ratings and qualitative feedback, an intermediate study investigated the influence of Ambisonic order, and the main study examined Envelopment, Externalisation, Timbral Balance, 
Voice Quality and OLE. Listening test results are presented, comparing OBR with established rendering solutions, 
alongside a novel objective analysis framework based on entropy measures and interaural coherence 
to investigate perceptual differences. The framework combines Energy Entropy (EE), Spectral Entropy (SE), 
Spherical Acoustic Spatial Entropy (SASE) and Interaural Coherence (IC), revealing that SE consistently 
tracks Timbral Balance, IC distinguishes the OBR profiles from benchmark renderers, and SASE predicts 
OLE and Timbral Balance. As a result of the iterative refinement detailed in this work, $OBR_{v2\_Ambient}$ performs at or above three commercial renderers. 
}

\maketitle

\section{INTRODUCTION}

Spatial audio technology is consumed through an increasing variety of platforms and devices. 
Spatial content present across streaming platforms, in gaming or videoconferencing systems typically employs 
one of the principal audio formats: channel-based audio (CBA), tailored to a predetermined loudspeaker 
configuration; object-based audio (OBA) which enables decoding flexibility through metadata attached to discrete audio objects; 
and scene-based audio (SBA) which refers to a sound field representation at a point in space, 
either recorded or synthesised using Ambisonic techniques~\cite{EBUtech}. 
On the reproduction side, the content can be consumed using speakers, soundbars or headphones, 
the latter being arguably the most common and accessible. This therefore justifies the efforts for improvement 
of binaural timbral and spatial fidelity, and translation between different systems. 

The Immersive Audio Model and Formats (IAMF) specification of the Alliance for Open Media (AOMedia),
commercially known as Eclipsa Audio, defines an audio container that AOMedia designed for applications with streaming capabilities~\cite{iamf}, with the first one to adopt the format being YouTube (since January 2025)~\cite{eclipsa_daw_blog}. The Open Audio Renderer (OAR) specification by AOMedia names the Open Binaural Renderer (OBR) as the default
renderer of channel-based audio elements to headphones~\cite{oar_spec}, and the OAR reference implementation
includes the OBR source code~\cite{oar_repo}. OBR is also available as a separate open-source library~\cite{OBR} and represents 
an open-source initiative maintained through an ongoing process of iterative evaluation and refinement. 
Herein the development of OBR is presented in the context of existing renderers, building on the evaluation 
methodology proposed in~\cite{sochaczewska2025}, which reports the objective analysis of the pilot study, and 
extending it with both the subjective results of the main listening tests and a novel entropy-based objective 
analysis that explains the perceptual differences between renderers.
This iterative refinement leads to an optimised $OBR_{Ambient}$ profile that performs at or above three 
commercial renderers in the main listening test, up from a deficit observed in the pilot.

\section{Binaural Reproduction}

Effective binaural reproduction is a complex problem and poses a significant number of challenges, affecting practitioners in music production and consumers experience~\cite{dewey2024practitioners}. By default, binaural rendering introduces spectral changes to the original signal, affecting the timbre and plausible translation from a multichannel loudspeaker playback system. Non-personalised solutions compromise accuracy and precision of binaural reproduction, leading to collapse of externalisation, increased front-back confusion, excessively wide sound stage and loss of distance perception~\cite{gille2025challenges, kearney2010depth}. Renderers which introduce a single type of virtual room easily suffer from a room divergence problem~\cite{gari2021towards}. Binaural rendering must compensate for the loudness mismatch that occurs due to the lessened sensitivity to low frequencies in the case of headphones reproduction~\cite{denk2021missing, king2023lfe} and spectral colouration in higher frequency range.

In the case of binaural reproduction using Ambisonics, the theoretical higher frequency limit of accurate reproduction is imposed by spatial aliasing above:
\begin{equation}
    f_{alias} \leq \frac{cN}{2\pi R} = N \times 624 \, \text{Hz}
    \label{eq:upper-freq-limit}
\end{equation}
assuming the head model of radius $R=0.0875~m$, maximum order $N$ and speed of sound $c=343~m/s$~\cite{woodworth1954experimental}. However, this limitation can be overcome by implementing a Magnitude-Least-Squares (MagLS) solution~\cite{zaunschirm2018binaural}. The MagLS technique preserves the magnitude spectrum of the measured HRTFs while applying phase correction to minimise spatial aliasing in the spherical harmonic representation. Below the spatial aliasing cutoff frequency, the standard least-squares spherical harmonic encoding is used without modification. Above this frequency, MagLS computes phase-corrected coefficients that match the measured HRTF magnitudes while maintaining phase continuity. By preserving magnitude information above the aliasing frequency while relaxing phase constraints, MagLS enables perceptually accurate binaural reproduction beyond the theoretical Ambisonic order limit.

The OBR library enables binaural rendering of channel-based, object-based, and Ambisonic formats. The channel- and object-based audio representations are processed by encoding the associated input signals into an intermediate Ambisonic bed, which is then rendered using a set of finite-impulse response (FIR) filters, matching its Ambisonic order. The detailed description of the OBR implementation can be found in \cite{rudzki_Eclipsa}.

Numerous approaches have been proposed for the evaluation of binaural rendering. Objective and perceptual models are explored ~\cite{mckenzie2025toward, mroz2027latency} provide quantitative metrics for binaural rendering quality. However, standardised perceptual evaluation frameworks remain underdeveloped, in part due to the confounding effects of room acoustics, content, listener expectation, expertise, and personalisation---factors that complicate reproducibility and reliability of subjective tests.

 The following assessment of binaural rendering quality builds upon the objective analysis reported in~\cite{sochaczewska2025, Sochaczewska2026perceptual} and involves perceptual evaluation implementing both holistic and detailed frameworks. The selection of renderers for investigation was made according to the criteria: 
\begin{itemize}
    \item integration of CBA and OBA approaches,
    \item compatibility with Audio Definition Model (ADM)~\cite{ADM} format files,
    \item widespread use in the music industry
    \item in the main test: the highest Overall Listening Experience (OLE) scores achieved in the pilot study.
\end{itemize}

\section{Pilot Study}

The initial version of OBR has been established via multiple perceptual evaluations: 17 listeners set the preferred 
direct-to-reverberant ratio (DRR) of hybrid binaural filters, which combine anechoic magnitude least-squares 
(MagLS) filters with a measured or simulated room response, for Ambisonic scenes~\cite{rudzki2023drr}. 
Their settings were clustered around a balanced DRR or fully anechoic rendering; the balanced setting was 
9.2~dB for the simulated room and 13.9~dB for the measured room. The second study described the design of 
OBR: MagLS filters for the KU100 dummy head, a simulated listening room sized and tuned to the guidelines of 
ITU-R BS.1116, hybrid filters with a default DRR of 9.2~dB, and the C++ library~\cite{rudzki_Eclipsa, rudzki2023improvements}. 

Prior to this research, a pilot study was conducted, to help establish the evaluation framework by comparing the 
initial OBR implementation against existing binaural renderers~\cite{sochaczewska2025, Sochaczewska2026perceptual}, and an extended 
discussion of this study is presented here. 
The pilot study was reported in detail in~\cite{sochaczewska2025}, whereas the discussion here focuses on 
the findings that informed the main study design and the subsequent renderer tuning.

Eight conditions were evaluated: the default $OBR_{v1}$; $OBR_{v1EQ}$, incorporating an experimental 
spectral correction curve; a popular open-source renderer; two proprietary renderers, one of which was 
tested in three binaural modes; and a stereo fold-down. Both $OBR_{v1}$ and $OBR_{v2}$ utilise the KU100 
Head-Related Transfer Function set (HRTF) from the SADIE II database~\cite{armstrong2018perceptual}. 
Information about the HRTFs used in the remaining renderers is not publicly available.

The pilot combined objective measurements with perceptual assessment. The objective evaluation methodology and its complete results---frequency response, interaural level difference (ILD), interaural time difference (ITD), interaural cross-correlation (IACC), direct-to-reverberant ratio (DRR), reverberation time (RT$_{60}$) and interaural coherence (IC), measured at virtual loudspeaker positions corresponding to a 7.1.4 configuration---are reported in~\cite{sochaczewska2025} and are not repeated here.

\subsection{Pilot Study: Methodology}

\begin{figure}[h!]
    \centering
    \includegraphics[width=1\linewidth]{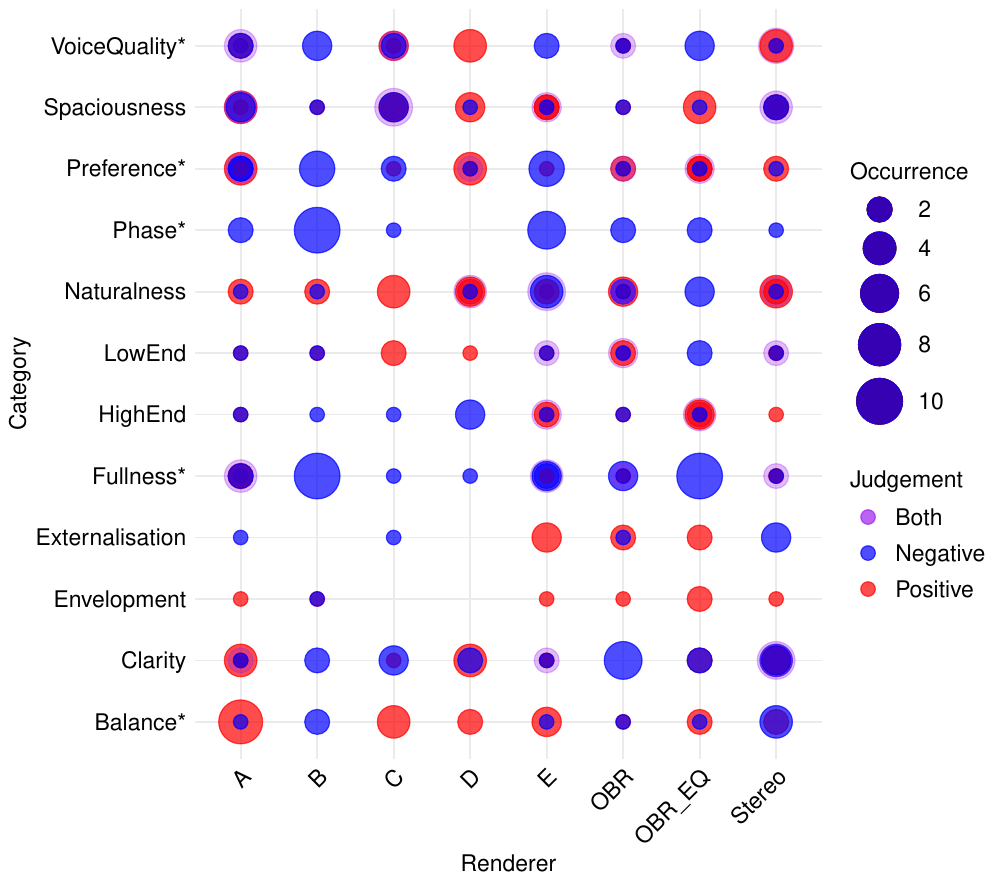}
    \caption{Qualitative analysis performed across all audio samples in pilot study. Attributes with asterisk were always directly proportional: negative judgement was an unwanted quality, while positive judgement was a preferred quality. Other categories were a subject to preference, for instance a "natural" sound could be followed by "boring", high externalisation could be followed by "artificial" or "weird", etc.}
    \label{fig:QA-Summary}
\end{figure}

In the pilot study, 19 audio professionals rated Overall Listening Experience (OLE) for music, speech and sound effects content using a MUSHRA-style interface without reference, followed by an open questionnaire without structured questions. Conforming with ITU-R BS.1534-3, only Experts were recruited; this allowed for inductive coding~\cite{thornberg2014grounded, charmaz2008grounded} of the qualitative responses (Fig.~\ref{fig:QA-Summary}). Together with the literature~\cite{zacharov2018sensory, reardon2017evaluation, armstrong2018perceptual}, the emergent codes supported the selection of attributes for the main study. Additionally, the results from the pilot study helped to identify areas for refinement, which were addressed in $OBR_{v2}$.

Feedback converged on three main observations that shaped the tuning presented in Section~\ref{sec:informed-tuning}. First, $OBR_{v1}$ lacked clarity and high-frequency definition, while the enhanced high-frequency detail of $OBR_{v1EQ}$ had more frequent mentions of envelopment. Second, voice quality emerged as a salient attribute, correlating with both renderer DRR and listener expectations for different content types: renderers with higher reverberation levels (lower DRR) received lower ratings for speech-centric content but were less detrimental to musical material, even though reverberation positively influences the externalisation of sounds such as noise and speech~\cite{catic2015role,best2020sound}; a single default virtual room with fixed parameters, likely diverging from the listener's own, may therefore undermine critical listening. Third, applying a spectral equalisation curve to the rendered output is not an optimal solution, as it affects both anechoic and reverberant parts of the signal, further interfering with timbral accuracy. Known sensitivity to DRR~\cite{zahorik2002direct} was later explored in the tuning process.

The complete pilot statistics, together with complete observations on content dependence and listener preference, are reported in~\cite{sochaczewska2025, Sochaczewska2026perceptual}; these observations led to the discrete rendering profiles optimised for specific content characteristics (Section \ref{sec:informed-tuning}).

\section{Informed Tuning} \label{sec:informed-tuning}

The tuning process synthesised critical listening observations with quantitative and qualitative pilot data to drive specific parameter optimisations.

\subsection{BRIRs Separation: Specular and Diffuse Elements}
The $OBR_{v1}$ lacked clarity and high-frequency definition, but operating on the combined Binaural Room Impulse Responses (BRIRs) with the anechoic part of the binaural output limits the degree of possible improvement. Separating the BRIRs into specular and diffuse elements enables more efficient, targeted tuning and supports the creation of multiple filter profiles, which can further serve as a creative tool to enhance externalisation, perceived distance and plausibility of reproduction. Profiles are generated according to the OBR's configuration file specifications, with filters synthesised for each from anechoic, specular, and diffuse spherical harmonic impulse responses (SH-IRs) and Head-Related Transfer Functions (HRTFs).

\subsection{Spherical Attenuation Algorithm}
Introduction of the Binaural Room Impulse Responses (BRIRs) helps to achieve externalisation in binaural rendering, but may negatively affect timbral fidelity of the sound, especially in contexts where certain conventions and expectations exist within audio production (i.e. dry, close voice sound in podcast production). The main aim of this tuning algorithm is to simulate a more focused sound scene in the attenuated area, positively contributing to timbral fidelity, particularly of speech and audio signals with transient nature. At the same time, this solution allows for preserving externalisation of sources outside of the attenuation region and offers plausible transition between the regions. Spatial Room Impulse Responses (SRIRs) are processed to create BRIRs using an Ambisonic decoding algorithm. Each SRIR is treated as a measurement of virtual loudspeaker in a spherical array, with a virtual Ambisonic microphone positioned at the center. This approach enables the synthesis of room acoustics in the spherical harmonics domain.

\begin{figure}[h!]
    \centering
    \includegraphics[width=1\linewidth]{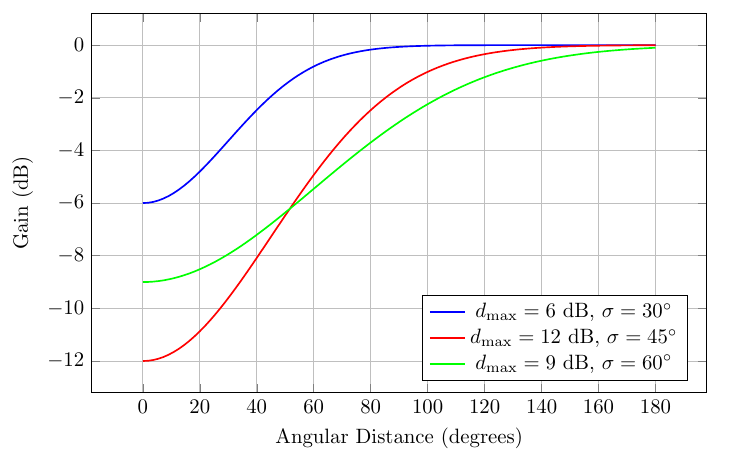}
    \caption{Spherical Attenuation Curves for different parameters.}
    \label{fig:spherical-att}
\end{figure}

The spherical attenuation algorithm models directional attenuation patterns using a half-Gaussian window function, enabling direction-dependent adjustment of the DRR. Attenuation is applied by modulating each virtual loudspeaker signal according to its angular distance from the frontal direction, using a directional weighting function referred to as the spherical attenuation curve, defined as:

\begin{equation}
    a(\theta_{\text{deg}}) = d_{\text{max}} \left[ \left( 1 - \exp\left( -\frac{1}{2} \frac{(\theta_{\text{deg}})^2}{\sigma_{\text{deg}}^2} \right) \right) - 1 \right]
\end{equation}

where $a(\theta_{\text{deg}})$ is the gain (dB) as a function of angular distance in degrees, $d_{\text{max}}$ is the maximum attenuation depth in decibels (dB) controlling the deepest reduction in gain, and $\sigma_{\text{deg}}$ is the standard deviation parameter (degrees) determining the angular width of the attenuation curve (Fig~\ref{fig:spherical-att}).

The Gaussian profile provides smooth directional transitions, avoiding abrupt changes that could introduce artifacts in the rendered audio. The two-parameter model ($d_{\text{max}}$, $\sigma$) allows fine-tuning of attenuation characteristics for different acoustic scenarios and listener preferences. Using both algorithms, the tuning was performed resulting in creation of three profiles: $OBR_{Direct}$, $OBR_{Ambient}$ and $OBR_{Reverberant}$. Their parameters are listed in detail in Table~\ref{tab:config_parameters}.

Spherical attenuation is applied to both specular and diffuse reverberant filters in the discrete spatial domain. Each filter component is processed with a configurable equalisation (EQ) and SH-IR diffuse-field energy level normalisation.
\begin{table*}[t!]
\tabcolsep8.1pt
\caption{Profiles and their respective parameters in $OBR_{v2}$. Reverberant Profile$^{\ast}$ is not evaluated in this study.}
\label{tab:config_parameters}
{
\small
\begin{tabular}{@{}p{3cm}p{3.5cm}p{4.5cm}p{4.5cm}@{}}\toprule
Property & Direct Profile & Ambient Profile & Reverberant Profile$^{\ast}$ \\\colrule
\textbf{IR Components} & Direct only & Direct + Specular + Diffuse & Direct + Specular + Diffuse \\      
\textbf{Direct Level} & $-14.12$\,dB & $-14.32$\,dB & ~$-14.34$\,dB \\
\textbf{Specular Level} & --- & ~$-35.4$\,dB & ~$-48.9$\,dB \\
\textbf{Diffuse Level} & --- & ~$-26.70$\,dB & ~$-21.63$\,dB \\
\textbf{Direct EQ} & High-shelf: $5.5$\,kHz, $+1.5$\,dB, $Q=0.8$ & High-shelf: $5.5$\,kHz, $+1.5$\,dB, $Q=0.8$ & None \\
\textbf{Specular EQ} & --- & HPF: $140$\,Hz, 5th order Butterworth & HPF: $140$\,Hz, 5th order Butterworth \\
\textbf{Diffuse EQ} & --- & HPF: $140$\,Hz (5th order) Peak: $7.6$\,kHz, $+1.8$\,dB, $Q=1.8$ & HPF: $140$\,Hz, 5th order Butterworth \\
\textbf{Spherical Attenuation} & None & Spec/Diff: 9\,dB depth, $0<=60^{\circ}$ & Spec/Diff: 9\,dB depth, $0<=60^{\circ}$ \\\botrule
\end{tabular}}
\end{table*}

Initial use of both left and right ear data from KU100 set introduced asymmetry which often helps with externalisation. However, this resulted in a spectral tilt at high frequencies when the sound source was positioned in the centre, causing a negative perceptual effect for some listeners. The decision has been made to substitute the right ear data with the azimuth-reversed left ear data and symmetrise dataset of the direct sound component, while keeping asymmetric processing in rendering reverberation. The impact of the tuning on the objective metrics of the resulting profiles, measured in comparison with the renderers selected for evaluation, is available in~\cite{sochaczewska2025}.

\section{Main Study}
Perceptual evaluation presents a significant challenge due to the multidimensional factors underpinning auditory perception~\cite{letowski1989sound}. This complexity necessitates methodological frameworks capable of systematically deconstructing subjective experiences into quantifiable components via both global and parametric (multidimensional) assessments. 

\subsection{Ambisonic Order Study}
As Ambisonics constitutes the foundation of OBR, the initial evaluation phase assessed the perceptual impact of spatial resolution. Two headphone listening tests compared $3^{\text{rd}}$- and $7^{\text{th}}$-order binaural renderings: an ABX discrimination task against a $7^{\text{th}}$-order reference ($N=16$; mean age 35.1) and an AB preference test of \textit{Overall Listening Experience} ($N=14$; mean age 32.9). Nearly all participants were audio professionals. Eight 10\,s 7.1.4 stimuli (orchestral, drama - dialog with moving sources, pop, voice moving around the listener, and an ESMA-3D street soundscape) were each presented twice via the GoListen platform, with A/B allocation and trial order randomised per participant.

\begin{figure}[h!]
    \centering
    \includegraphics[width=0.85\linewidth]{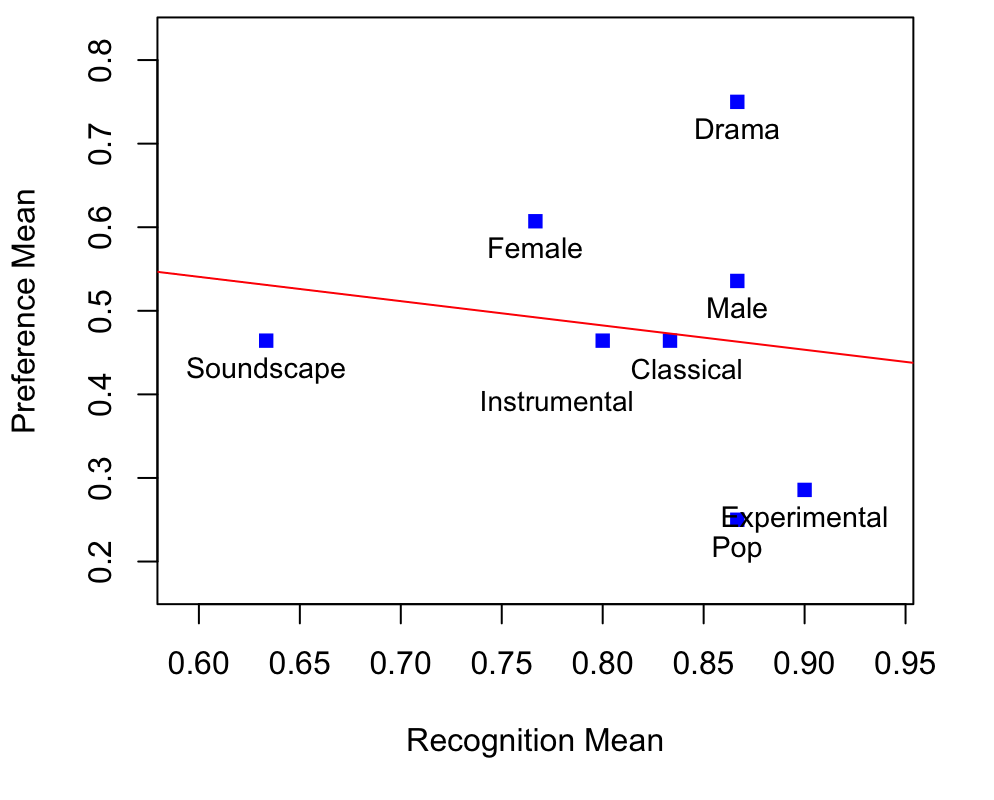}
    \caption{Recognition vs Preference of $7^{\text{th}}$ Ambisonic Order.}
    \label{fig:recvspref}
\end{figure}

The discrimination task resulted in recognition at 80.5\% of correct answers, with binomial $p<.001$; 13 of 16 listeners individually above chance) for all stimuli except the soundscape (62.5\%, $p=.11$), and responses were largely consistent across repetitions (70\%). The preference task showed no overall direction ($7^{\text{th}}$ order chosen in 50.4\% of trials, $p=.95$) and 56\% consistency (Fig.~\ref{fig:recvspref}). The only stimulus that proved reliable preference was Drama, which favoured $7^{\text{th}}$ order (79\%, Holm-corrected $p=.03$). The difference between orders is therefore audible to trained listeners but not perceived as an improvement. 

\begin{figure}[h!]
    \centering
    \includegraphics[width=1\linewidth]{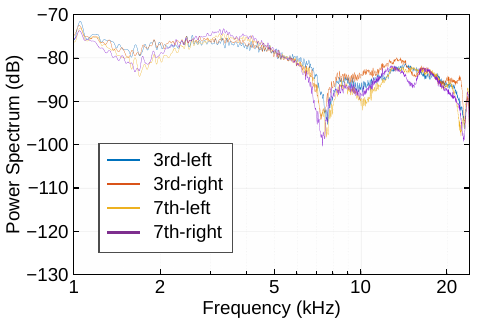}
    \caption{The power spectrum of the $3^{\text{rd}}$ vs the $7^{\text{th}}$-order for the left and the right ear signals. Stimuli: pink noise at the points corresponding to the stereo channels.}
    \label{fig:3vs7}
\end{figure}

Higher-order rendering reproduces the spectral detail of the non-individualised HRTF more precisely, notably around 1.7 and 7\,kHz (Fig.~\ref{fig:3vs7}). The use of non-individualised HRTFs introduces potential for perceptual mismatch when listener-specific characteristics diverge from the measurement dataset. Qualitative feedback and recognition test performance suggest that such mismatches may manifest as altered clarity, modified apparent source width, or perceived displacement of centred sources with strong harmonic structure. The inherent spectral smoothing of lower-order Ambisonic processing may reduce sensitivity to HRTF individualisation, offering a potential explanation for the observed preference for $3^{\text{rd}}$-order rendering in one of the examples. Given no perceptual benefit of $7^{\text{th}}$ order and its fourfold channel count, $3^{\text{rd}}$ order was selected for further evaluation.

While the pilot study utilised a global approach, focusing exclusively on the \textit{Overall Listening Experience} (OLE), the subsequent thematic analysis of the qualitative feedback, synthesised with existing literature, identified recurring perceptual dimensions that structured the main study design. 
Consequently, the expanded evaluation framework assessed five discrete attributes encompassing both timbral and 
spatial qualities as shown in Table~\ref{tab:attributes-summary}, further supplemented by an objective analysis 
using entropy-based metrics and interaural coherence, whose results are presented in 
Section~\ref{subsec:entropy_iacc_analysis}.

\begin{table*}[t]
\caption{Attributes with definitions and end-points}
\label{tab:attributes-summary}
\centering
\small
\begin{tabular}{@{}p{2.5cm}p{5.5cm}p{2.5cm}p{2.5cm}p{2.5cm}@{}}
\toprule
Attribute & Definition & End-point $+50$ & Middle & End-point $-50$ \\
\colrule
\textit{Voice Quality} & Evaluate the sound stimuli in terms of voice quality using your subjective judgement. & Excellent & Fair & Bad \\
\textit{Envelopment} & Degree of being surrounded by a source, scene or ensemble / Feeling of being located in the middle of the audio scene & Completely enveloping & Neither enveloping nor not-enveloping & Not enveloping \\
\textit{Externalisation} & Does the sound appear to be inside your head or outside of your head? & Outside of the head & Neither outside nor inside of the head & Inside of the head \\
\textit{Overall Listening Experience} & Evaluate the sound stimuli in terms of your preference & Strongly like & Neither like nor dislike & Strongly dislike \\
\textit{Timbral Balance} & Denotes the balance between bass and treble. Dark: Excessive bass; Neutral: Bass and treble perceived equally loud; Bright: Excessive treble. & Bright & Neutral (well-balanced) & Dark \\
\botrule
\end{tabular}
\end{table*}

The main evaluation retained the three top-performing external renderers from the pilot study, alongside the initial prototype ($OBR_{v1}$) and the updated iteration ($OBR_{v2}$). The latter was assessed via two distinct profiles: $OBR_{Ambient}$ and $OBR_{Direct}$.\footnote{A third proposed profile, $OBR_{Reverberant}$, was excluded from this evaluation.} This selection was primarily subjected to objective evaluation, reported in~\cite{sochaczewska2025}. Ratings were collected on a continuous bipolar scale ($-50$ to $+50$) where higher values denoted superior performance, with the exception of \textit{Timbral Balance}, which employed a centered optimum at $0$. To ensure statistical consistency with other metrics, these scores were subsequently transformed for analysis:$$S^* = 50 - |S_{raw}|$$
 The timbral fidelity is proven to constitute up to 70\% of the judgment of the audio quality~\cite{rumsey2005relative}. The authors acknowledge the limitations inherent in this simplified assessment of timbral balance~\cite{ITU-R-BS.2399-0}; a more comprehensive approach would independently evaluate low, mid, and high frequency ranges; however, such granularity would have extended the duration and cognitive load beyond acceptable limits for the current study design. Future work will include a more comprehensive timbral fidelity evaluation focused specifically on musical content.
 
\subsection{Audio Samples}
 To evaluate the perception of timbral and spatial fidelity, stimuli were curated to encompass a broad range of spectral and dynamic contexts. The dataset included orchestral and electronic music, broadcast speech, and narrative sound design, featuring varying degrees of reverberation and spatial complexity (e.g., static true center, phantom center, stereo pairs, and dynamic trajectories). All samples were standardised to a duration of $30 \text{ s}$ and sourced from 7.1.4 channel-based masters:\begin{enumerate}\item \textbf{Orchestral} — \textit{Train Journey} (mvt. 2) by Volker Bertelmann; 2L-Prism microphone array recording from ECHO Project~\cite{lee_2025_15268471}.\item \textbf{Documentary} — Female speech (phantom center) in room ambience and environmental Foley (e.g., crackling fire, ticking clock); custom production.\item \textbf{Audiobook} — \textit{The Dogs} by Michael Stewart; English male voice-over (true center) with immersive sound design; custom production.\item \textbf{Broadcast} — Female speech (Polish); dry recording using a dynamic microphone (true center).\item \textbf{Podcast} — Dual male voices (English/German); condenser microphone recording with moderate reverberation (stereo pair).\item \textbf{Dynamic Speech} — Female voice with automated trajectory (front-to-back) and accompanying sound effects.\item \textbf{Pop/Soul} — Music with female vocal track; 7.1.4 stem remix of initially stereo production.\item \textbf{Electronic} — Original composition produced specifically for immersive format; custom production.\end{enumerate}

Both studies were approved by the University of York's Physical Sciences Ethics Committee (ethic consent number Sochaczewska20250321).

\subsection{Subjective Ratings}
Prior research indicates that listener training and familiarity with stimuli significantly enhance the ability to evaluate spatial and timbral attributes~\cite{rumsey2005relationships}. Consequently, participation was restricted to individuals demonstrating relevant background experience, specifically: spatial audio researchers, musicians, and recording or mixing engineers with multichannel workflows.

Participants were then divided into two groups based on their professional experience: \begin{itemize} \item \textbf{Experts:} Individuals possessing over 15 years of experience or an established career in the audio engineering or spatial audio industries. \item \textbf{Non-Experts:} Participants with limited experience in sound engineering, spatial audio or music. \end{itemize}

\begin{figure*}[t]
\begin{center}
\includegraphics[width=0.84\linewidth]{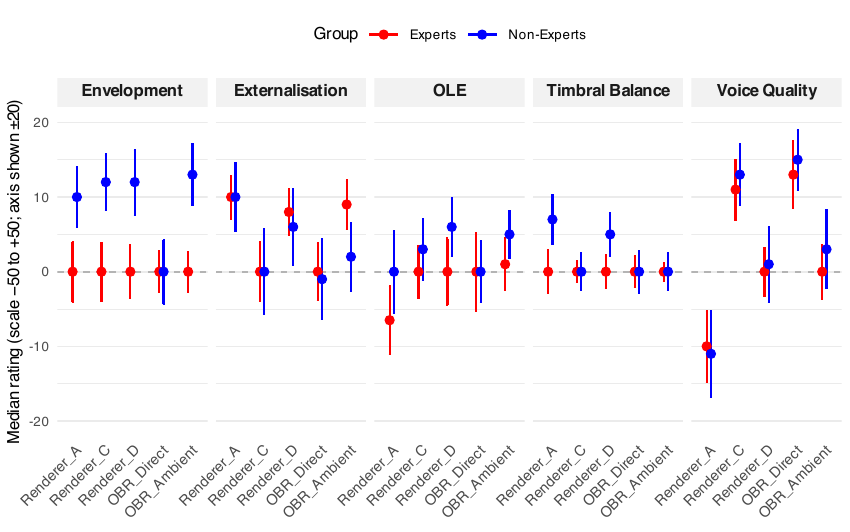}
\caption{Rating Scores for Experts and Non-Experts. Medians and associated non-parametric 95\% confidence intervals for data obtained from the listening tests (notch edges are removed for readability). The values for Timbral Balance are not transformed here (0 is an optimal value).}
\label{fig:ExpertsVsNonExperts}
\end{center}
\end{figure*}

\textbf{Demographics:} A total of 39 participants were divided into two groups based on their professional experience. The Experts group comprised individuals with over 15 years of experience or an established career in audio engineering or spatial audio ($N=20$; median age 39 years, $SD=9$). The Non-Experts group comprised participants with limited experience in sound engineering, spatial audio or music ($N=19$; median age 30 years, $SD=9.4$). The gender distribution included 8 females (4 per group) and 31 males (16 expert, 15 non-expert). Sixteen of the participants were also part of the listening panel in the pilot study prior to the main test. All subjects reported normal hearing. Sixteen subjects used Sennheiser HD650 headphones, qualified as reference headphones, as they were used for all renderer tuning. The remaining participants used various other studio-grade models. There was insufficient data for any other single model to support a meaningful analysis of the headphone effect, although it is acknowledged as a potential source of variability.
Data analysis was conducted at both the population level and stratified by experience. The results for those two groups and all of the investigated attributes are presented in Fig.~\ref{fig:ExpertsVsNonExperts}. The Expert group demonstrated greater criticality in the assessment of \textit{Envelopment}, yielding consistently lower mean scores than Non-Experts. Conversely, Experts rated the \textit{Externalisation} of $OBR_{v2,Ambient}$ significantly higher. No statistically significant inter-group differences were observed for the remaining attributes.

The sets of answers from three participants are not complete due to connectivity issues of the testing platform. Data were first checked for outliers and normality. Shapiro-Wilk tests indicated deviations from normality in specific conditions ($p < 0.05$). While sporadic outliers were detected, they were deemed to represent genuine variations in subjective response rather than measurement artifacts. Consequently, all data points were retained. Sensitivity checks confirmed that the inclusion of extreme outliers did not alter the statistical results. Sphericity was assessed using Mauchly's test, with Greenhouse-Geisser corrections applied where necessary. The mixed-design ANOVA revealed a significant main effect of the Renderer Condition on all attribute ratings (see Table~\ref{tab:ANOVA-renderer}).

\begin{table}[!ht]
    \centering
    \small
    \caption{Mixed ANOVA results for Renderer as the main effect.}
    \label{tab:ANOVA-renderer}
    \setlength{\tabcolsep}{4pt}
    \begin{tabular}{l S[table-format=2.3] S[table-format=<1.3] S[table-format=1.3]}
    \toprule
        Attribute & {F} & {$p$} & {$\eta^{2}_G$} \\
    \colrule
        Envelopment      & 3.938  & 0.010 & 0.042 \\
        Externalisation  & 15.145 & <0.001 & 0.163 \\
        Timbral Balance  & 6.045  & <0.001 & 0.067 \\
        Voice Quality    & 19.662 & <0.001 & 0.226 \\
        OLE              & 3.980  & 0.004 & 0.048 \\
    \botrule
    \end{tabular}
\end{table}

Renderers which do not introduce reverberation generally yielded superior ratings for \textit{Voice Quality} at the expense of \textit{Externalisation} and \textit{Envelopment}. Regarding timbral fidelity, $OBR_{v2,Ambient}$ demonstrated greater spectral neutrality (lower coloration) than both $Renderer_A$ and $Renderer_D$. Furthermore, $OBR_{v2,Ambient}$ achieved a significantly higher OLE rating compared to $Renderer_A$. All statistically significant pairwise comparisons are summarised in Table~\ref{tab:pairwise} (reporting Bonferroni-adjusted $p$-values).

\begin{table*}[t]
    \centering
    \caption{Pairwise comparisons of mean scores across renderers. Only statistically significant differences are listed. The higher scoring renderer is highlighted in \textbf{bold}.}
    \label{tab:pairwise}
    \begin{tabular}{ll S[table-format=2.0] S[table-format=2.0] S[table-format=+1.2] S[table-format=2.0] S[table-format=<1.3]}
    \toprule
        Group 1 & Group 2 & {$n_1$} & {$n_2$} & {$t$-stat} & {$df$} & {$p_{\text{adj}}$} \\
    \colrule
    \multicolumn{7}{l}{Attribute: Voice Quality} \\
        $Renderer_A$ & $\bm{Renderer_C}$  & 39 & 39 & -6.12 & 38 & <0.01 \\
        $Renderer_A$ & $\bm{Renderer_D}$  & 39 & 39 & -4.61 & 38 & <0.01 \\
        $Renderer_A$ & $\bm{OBR_{Direct}}$  & 39 & 39 & -5.76 & 38 & <0.01 \\
        $Renderer_A$ & $\bm{OBR_{Ambient}}$ & 39 & 39 & -4.60 & 38 & <0.01 \\
        $\bm{Renderer_C}$ & $Renderer_D$  & 39 & 39 & 3.76  & 38 & <0.01 \\
        $\bm{Renderer_C}$ & $OBR_{Ambient}$ & 39 & 39 & 3.05  & 38 & 0.042 \\
        $Renderer_D$ & $\bm{OBR_{Direct}}$  & 39 & 39 & -3.64 & 38 & <0.01 \\
        $\bm{OBR_{Direct}}$ & $OBR_{Ambient}$ & 39 & 39 & 3.11  & 38 & 0.035 \\
    \colrule
    \multicolumn{7}{l}{Attribute: Envelopment} \\
        $OBR_{Direct}$ & $\bm{OBR_{Ambient}}$ & 37 & 37 & -3.71 & 36 & <0.01 \\
    \colrule
    \multicolumn{7}{l}{Attribute: Externalisation} \\
        $\bm{Renderer_A}$ & $Renderer_C$  & 38 & 38 & 3.72  & 37 & <0.01 \\
        $\bm{Renderer_A}$ & $OBR_{Direct}$  & 38 & 38 & 5.00  & 37 & <0.01 \\
        $Renderer_C$ & $\bm{Renderer_D}$  & 38 & 38 & -3.64 & 37 & <0.01 \\
        $\bm{Renderer_D}$ & $OBR_{Direct}$  & 38 & 38 & 5.66  & 37 & <0.01 \\
        $OBR_{Direct}$ & $\bm{OBR_{Ambient}}$ & 38 & 38 & -5.10 & 37 & <0.01 \\
    \colrule
    \multicolumn{7}{l}{Attribute: Timbral Balance} \\
        $Renderer_A$ & $\bm{Renderer_C}$  & 38 & 38 & -3.38 & 37 & 0.017 \\
        $Renderer_A$ & $\bm{OBR_{Ambient}}$ & 38 & 38 & -4.35 & 37 & <0.01 \\
        $Renderer_D$ & $\bm{OBR_{Ambient}}$ & 38 & 38 & -3.45 & 37 & 0.014 \\
    \colrule
    \multicolumn{7}{l}{Attribute: OLE} \\
        $Renderer_A$ & $\bm{Renderer_D}$  & 39 & 39 & -3.53 & 38 & 0.011 \\
        $Renderer_A$ & $\bm{OBR_{Ambient}}$ & 39 & 39 & -3.72 & 38 & <0.01 \\
    \botrule
    \end{tabular}
\end{table*}

The restriction of specific stimuli to relevant attributes (e.g., speech samples for \textit{Voice Quality}) resulted in a non-uniform dataset, constraining the cross-correlation analysis. Within this limited set, Pearson coefficients indicated a high degree of independence between perceptual dimensions. \textit{Voice Quality} showed the strongest association with \textit{OLE} ($r = 0.39$), suggesting a moderate predictive relationship, while correlations for the remaining attributes were negligible ($r < 0.15$). Aside from a weak relationship between \textit{Envelopment} and \textit{Externalisation} ($r = 0.25$), the low inter-attribute covariance suggests that \textit{OLE} was not dominated by any single spatial or timbral parameter.

\subsection{Objective Metrics}
\label{subsec:entropy_iacc_analysis}
To contextualize the perceptual differences between renderers, the rendered test signals were analysed using a combination of Shannon-entropy-based metrics and Interaural Coherence (IC). 
Such metrics have proven effective for numerous signal analysis tasks in both the temporal and spectral domains. These metrics, described in detail below, were selected due to their particular suitability for the analysis of binaural signals.

Energy Entropy (EE) measures the presence of transients and abrupt changes in a time-domain audio signal, and has been previously employed for audio event classification ~\cite{nam2002event,giannakopoulos2007multi}. 
On the spectral front, Spectral Entropy (SE) has been used to improve automatic speech recognition in noisy environments by detecting speech formants ~\cite{Misra2004}, and to predict speech intelligibility in distorted signals ~\cite{stilp2010cochlea}.

More recently, entropy measures have played a significant role in the study of Acoustic Scene Complexity (ASC) ~\cite{weisser2019complex}, with EE and SE quantifying the spectro-temporal variability of soundscapes, which contributes to the perception of complexity and listening effort in subjective tests ~\cite{JorgensenEffects}. 
This entropy framework has been extended to the spatial domain with Spherical Acoustic Spatial Entropy (SASE) as an additional predictor of perceived ASC alongside EE and SE ~\cite{resti2026spherical}, having also been integrated in joint audio-visual complexity models ~\cite{Resti2026mav-c:}.

To further examine the rendered binaural signals, IC is included as a further descriptor, following the method proposed in ~\cite{rudzki2023drr} for the perceptual evaluation of direct-to-reverberant ratio in virtual ambisonic listening spaces.
IC is derived from the magnitude-squared coherence between the left and right channels of the binaural render, smoothed into 40 equivalent rectangular bandwidth (ERB) bands and averaged into a single value across a chosen frequency range.
The original study used anechoic MagLS renders and averaged over 355~Hz to 2840~Hz.
In this study, the averaging band is instead aligned with the frequency range already used for SE (16~Hz to 10~kHz), so that the timbral and interaural descriptors are computed over a consistent range.
Because the renders evaluated here include renderer-specific reverberant processing, rather than the anechoic material used in the original study, IC differences reported below may reflect real diffuse reverberation in addition to the head-related and content effects the metric was originally designed to isolate.
A broadband, time-domain formulation of interaural similarity, the IACC, was also examined, but was found to not reflect the interaural cue region most relevant to the attributes under evaluation here, and is not reported further.

In this study, this framework is adapted to evaluate binaural rendering profiles. 
EE, SE, SASE and IC are deployed as objective proxies to quantify how different renderers alter the inherent temporal, spectral, spatial and interaural attributes of the 7.1.4 source material. 
This approach enables richer insights into the results of the perceptual evaluation.

\subsection{Relating Objective to Subjective}
To investigate the relationship between renderer-induced signal changes and subjective ratings, EE, SE, SASE and IC were extracted for all evaluated stimuli.
The analysed subjective dataset comprises 4825 ratings from 39 participants across five perceptual attributes, evaluating nine items rendered through five configurations: $OBR_{Direct}$, $OBR_{Ambient}$, $Renderer_A$, $Renderer_C$, and $Renderer_D$.

Consistent with existing literature, EE and SE were computed on the mono downmixed binaural renders using 30\,ms analysis windows with a 10\,ms step size.
Conversely, SASE was computed directly on the 7.1.4 source material to quantify the spatial distribution of energy across the 12 discrete loudspeaker channels.
Because SASE evaluates the energy distribution of the master directly, it provides a baseline of inherent spatial complexity for each item across all renderers.
In contrast, IC was computed directly on the binaural renders themselves.

To isolate the perceptual impact of the renderers, between-item variance was removed prior to analysis.
This was achieved using two approaches: applying within-item centring to calculate partial correlations, and treating the item as a fixed effect in Linear Mixed Models (LMMs).

\subsubsection{Signal Evaluation}

An initial objective evaluation was conducted on signal changes introduced by each renderer.
SE is more sensitive to renderer choice than EE.
Mean EE exhibited a range of 0.019 bits across the five renderers, from 2.953 for $OBR_{Direct}$ to 2.972 for $Renderer_D$.
Conversely, mean SE exhibited a range of 0.164 bits, from 3.064 to 3.228.
SE appears to effectively rank the renderers, with $OBR_{Direct}$ being the most spectrally conservative, followed by $OBR_{Ambient}$, and the three benchmark renderers at the higher end, indicating higher coloration.
Due to its architecture, SASE is computed from the source 7.1.4 content prior to rendering and is therefore identical across all renderers for a given item by design ($\approx 1.399$ on average across the item set).
This property enables its later use as a descriptor of the inherent spatial distribution of each signal.

\begin{figure}[t!]
    \centering
    \includegraphics[width=\linewidth]{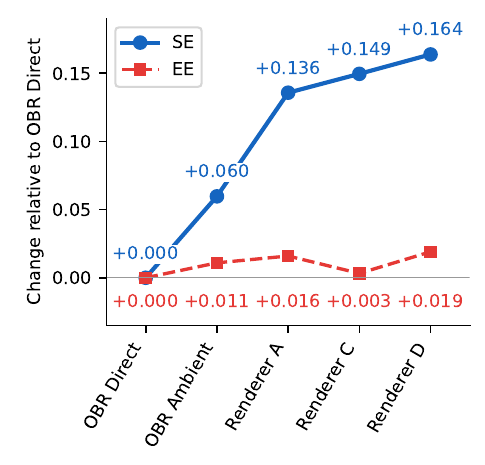}
    \caption{Mean EE and SE change relative to $OBR_{Direct}$, averaged across all items.}
    \label{fig:signal_distortion}
\end{figure}

This pattern confirms that the SE increase (+0.164 at $Renderer_D$) is an order of magnitude larger than the corresponding EE change (+0.019) (see Fig.~\ref{fig:signal_distortion}).

IC follows a different pattern, primarily separating renderers by implementation, i.e., OBR versus the three benchmarked renderers, 
rather than by profile.
Table~\ref{tab:ic_renderer} reports the mean IC per renderer, averaged across all items, alongside a paired Wilcoxon signed-rank test against $OBR_{Direct}$.
The resulting ordering of $Renderer_A > Renderer_D > Renderer_C > OBR_{Ambient} > OBR_{Direct}$, 
was unchanged when any single item was removed from the average, 
and equivalent pairwise tests confirmed that $OBR_{Ambient}$ also differs significantly from $Renderer_A$, $Renderer_C$ and $Renderer_D$ ($p < 0.01$ in all cases), 
while the two OBR profiles are not significantly different from each other.
Unlike SE, which increases monotonically with renderer-introduced reverberation, 
IC therefore appears more sensitive to renderer-specific processing than to the presence of reverberation alone, 
as $OBR_{Direct}$ and $OBR_{Ambient}$ behave near-identically on this metric despite the differences in their reverberant content.

\begin{table}[t!]
    \centering
    \caption{Mean interaural coherence (IC) by renderer in the 16\,Hz--10\,kHz band, averaged across all items, with a paired Wilcoxon signed-rank $p$-value against $OBR_{Direct}$.}
    \label{tab:ic_renderer}
    \begin{tabular}{lcc}
    \toprule
        Renderer & Mean IC & $p$ vs.\ $OBR_{Direct}$ \\
    \colrule
        $OBR_{Direct}$  & 0.701 & - \\
        $OBR_{Ambient}$ & 0.705 & $0.250$ \\
        $Renderer_C$  & 0.734 & $0.004$ \\
        $Renderer_D$  & 0.751 & $0.008$ \\
        $Renderer_A$  & 0.776 & $0.020$ \\
    \botrule
    \end{tabular}
\end{table}

\subsubsection{Predicting Perceptual Attributes}\label{sec:predicting_attrs}

Correlations between objective metrics and perceptual ratings can be confounded by the inherent attributes of the audio stimuli. To address this, the same item-decoupling approach described above~\cite{enders2007centering} was applied at the level of individual perceptual attributes.

In a partial correlation analysis, higher SE strongly predicted higher ratings for Timbral Balance (partial $r = +0.642$, $p = 0.001$).
Higher EE was inversely correlated with Voice Quality scores (partial $r = -0.596$, $p = 0.019$), while its positive association with Externalisation (partial $r = +0.402$) did not reach significance by a small margin ($p = 0.051$).

\begin{figure}[t!]
    \centering
    \includegraphics[width=\linewidth]{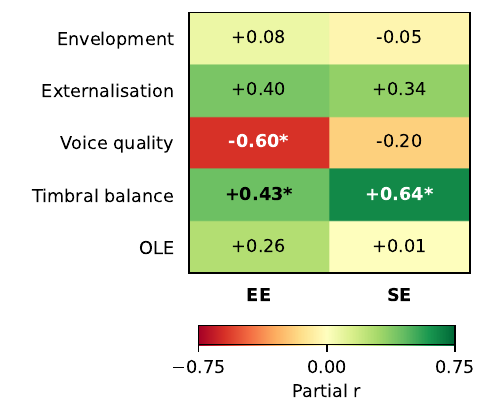}
    \caption{Partial correlations between EE/SE and each perceptual attribute after within-item centring ($n=25$ conditions, * $p<0.05$, permutation test).}
    \label{fig:partial_r}
\end{figure}

Fig.~\ref{fig:partial_r} summarises these partial correlations across all five attributes.
These observations were supported by the LMM analysis, which confirmed EE as a predictor of Externalisation ($z=4.55$, $p<0.001$), Voice Quality ($z=-11.05$, $p<0.001$), and Timbral Balance ($z=4.95$, $p<0.001$), while SE was a predictor of Externalisation ($z=3.00$, $p=0.003$) and Timbral Balance ($z=7.53$, $p<0.001$).
The LMM also indicated that SASE independently predicted OLE ($p = 0.0029$) and Timbral Balance ($p = 0.0295$).
SASE is examined in greater detail in Section \ref{sec:source_complexity_mod}.
LMMs were fit using restricted maximum likelihood followed by Wald tests without small sample degrees of freedom correction, given the large number of ratings per model.

Following the same modelling approach, IC showed a different set of results.
At the condition level, the correlation between IC and Timbral Balance was positive but did not reach significance ($r = 0.353$, $p = 0.083$).
Table~\ref{tab:ic_lmm} reports the individual-level LMM results for IC as a predictor of Timbral Balance and Externalisation, both before and after item is added as a fixed effect.
Once item was accounted for, IC was a strong predictor of Timbral Balance, consistent in direction with default correlation, and proving to be stable under a leave-one-item-out check.
IC was also a significant predictor of Externalisation (in the adjusted case).

Table~\ref{tab:ic_lmm} shows that this relationship reverses in sign once item is added as a fixed effect, suggesting that the association between IC and Externalisation differs at the between-item and within-item levels.
Both observed directions were stable under a leave-one-item-out verification, suggesting a genuine divergence between the between-item and within-item relationships.
A nominally significant item-adjusted effect on Voice Quality did not survive this check, and is therefore not reported further in the interest of space.
No comparable relationship was found for Envelopment or OLE.

\begin{table}[b!]
    \centering
    \caption{Individual-level LMM results for IC as a predictor of subjective ratings, before (default) and after adding content item as a fixed effect (adjusted). Envelopment, Voice Quality and OLE are omitted, as no robust effect was found for these attributes.}
    \label{tab:ic_lmm}
    \begin{tabular}{l S[table-format=+1.2] S[table-format=<1.3] S[table-format=+1.2] S[table-format=<1.3]}
    \toprule
         & \multicolumn{2}{c}{Default} & \multicolumn{2}{c}{Adjusted} \\
        Attribute & {$z$} & {$p$} & {$z$} & {$p$} \\
    \colrule
        Timbral Balance  & +4.40 & <0.001 & +6.65 & <0.001 \\
        Externalisation  & -2.99 & 0.003  & +3.01 & 0.003 \\
    \botrule
    \end{tabular}
\end{table}

\subsubsection{Signal Change versus Perceptual Change}

To determine whether relative entropy changes between renderers correspond to changes in listener ratings, metric deltas were analysed on a per-item basis.
When comparing the transition from $OBR_{Direct}$ to $OBR_{Ambient}$ ($n = 5$), strong correlations are observed between several metric and perceptual attribute deltas.
For instance, changes in mean SE are highly correlated with changes in Externalisation ($r = +0.889$) and Envelopment ($r = +0.876$), highlighting the association between increased SE and spatial perception.
Similarly, shifts in mean EE strongly predicted changes in OLE ($r = +0.807$) and Externalisation ($r = +0.764$).
Conversely, changes in Voice Quality show a negative correlation with EE deltas ($r = -0.674$) and no meaningful relationship with SE deltas ($r = -0.079$).
The limited sample size at the item level in these correlations means that further validation is needed.

\begin{figure}[t!]
    \centering
    \includegraphics[width=\linewidth]{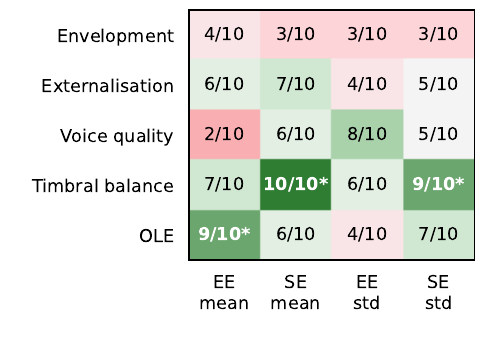}
    \caption{Sign consistency of the per-item delta correlation ($r_P$) between metric change and rating change across all 10 renderer pairs, for EE and SE (mean and standard deviation). Cells report the number of pairs out of 10 with the same sign (* binomial $p<0.05$).}
    \label{fig:sign_consistency}
\end{figure}

To establish the robustness of the above findings, directional sign consistency was evaluated across all 10 possible renderer pairs.
Results show a consistent relationship between SE and Timbral Balance: in 10 out of 10 renderer pairings, 
an increase in SE coincided with an increase in Timbral Balance (binomial $p = 0.002$).
Mean EE also tracked OLE in 9 out of 10 pairings ($p = 0.021$).
However, it is worth noting that this consistency is both metric and attribute-dependent.
For example, mean SE tracked Envelopment in only 3 out of 10 pairings.
Fig.~\ref{fig:sign_consistency} presents the full sign consistency matrix across both metric forms and all five attributes.

These observed relationships were further validated via a replication on deltas on a participant basis.
For the transition between $OBR_{Direct}$ and $OBR_{Ambient}$, the objective metric change for each item was paired directly 
with the corresponding rating change reported by each individual listener, 
yielding a substantially larger sample size ($n = 185$-$195$ observations per attribute).
Predictably, the introduction of individual subjective variance reduced the absolute magnitude of the Pearson correlation coefficients compared to the aggregated per-item analysis.
Nevertheless, the directional trends remained notably consistent.
The strongest effects were the negative correlation between EE changes and Voice Quality ($r = -0.253$, $p < 0.001$), 
the positive correlation between EE changes and Timbral Balance ($r = +0.230$, $p = 0.003$), 
and the positive correlation between SE changes and Timbral Balance ($r = +0.203$, $p = 0.008$).
EE shifts also predicted OLE ($r = +0.223$, $p = 0.005$) and SE shifts predicted OLE ($r = +0.209$, $p = 0.006$).

\begin{figure*}[t!]
    \centering
    \includegraphics[width=0.85\linewidth]{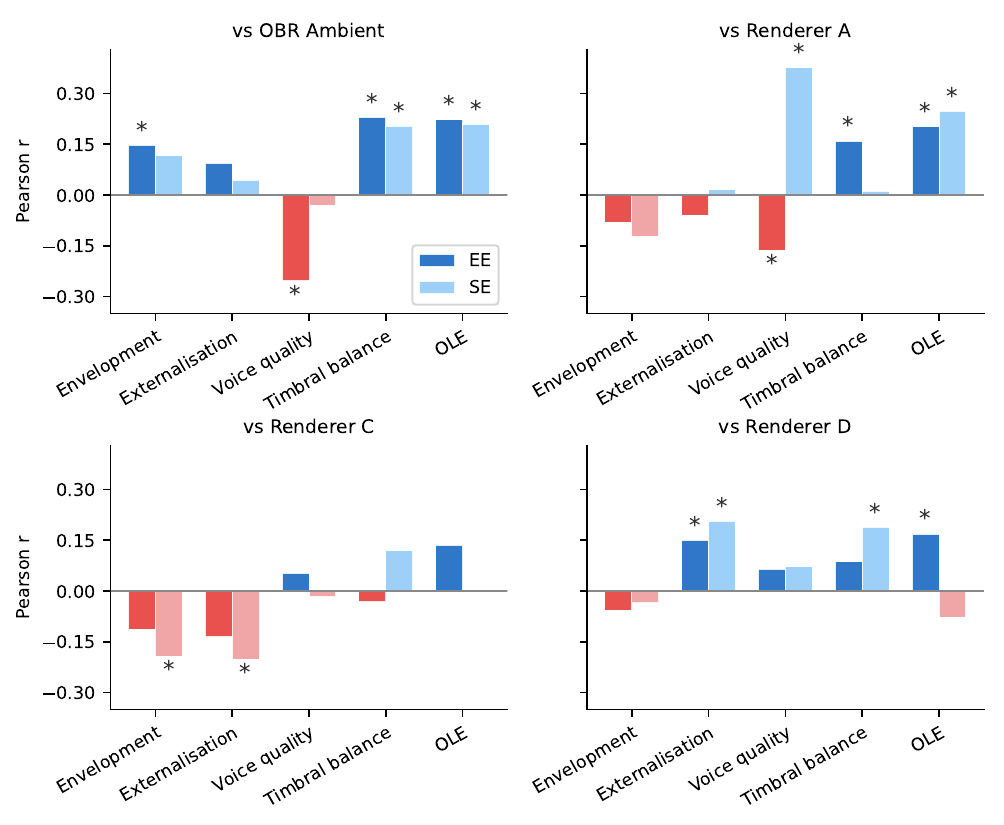}
    \caption{Participant Pearson correlations between metric deltas and rating deltas for $OBR_{Direct}$ versus each of the other four renderers (* permutation $p<0.05$).}
    \label{fig:participant_delta}
\end{figure*}

The same replication analysis was repeated for all 10 ordered renderer pairs, showing largely consistent patterns across pairs.
SE changes correlated positively with Timbral Balance changes in all 10 pairs, and EE changes correlated positively with OLE in 9 of 10 pairs.
The negative relationship between EE changes and Voice Quality was replicated (directionally) in 8 of 10 pairs, 
and EE changes correlated positively with Timbral Balance in 7 of 10 pairs.

These paired results support the primary $OBR_{Direct}$ to $OBR_{Ambient}$ finding, 
with the strongest delta relationships replicating across the wider set of renderer transitions, despite noise from subjective ratings.
This pattern holds for $OBR_{Direct}$ against each of the other four renderers, 
confirming that the Timbral Balance and OLE effects are not restricted to the $OBR_{Ambient}$ comparison (see Fig.~\ref{fig:participant_delta}).

\subsubsection{The Role of Source Spatial Complexity}\label{sec:source_complexity_mod}

The perceptual impact of signal-level modifications appears to depend on the spatial complexity of the original 
source material, quantified here via SASE.
As reported in Section~\ref{sec:predicting_attrs}, the individual-level LMM ($n = 950$-$975$ ratings, participant random intercept) 
found that SASE independently predicted OLE ($\beta_{\text{std}} = +0.089$, $p = 0.0029$) and Timbral Balance ($\beta_{\text{std}} = -0.069$, $p = 0.0295$), 
indicating a genuine, if modest, effect of source spatial complexity on perceptual ratings beyond what renderer choice alone explains.

Independent support for interpreting SASE as a descriptor of spatial complexity comes from its relationship with IC.
Across the conditions for which SASE is defined (Broadcast, being effectively monophonic, is excluded), 
higher SASE was associated with lower IC in the rendered output (Spearman $\rho = -0.376$, $p = 0.017$).
This is the expected direction, as source material with a more spatially distributed energy pattern should, 
on average, produce a more decorrelated binaural signal once rendered.
The fact that a metric computed on the pre-render multichannel source aligns with one computed on the post-render binaural 
output, despite being derived independently and from different stages of the rendering chain, 
further supports this interpretation.

At the coarser condition level (collapsing to $n=25$ renderer-item means, effectively 8-9 unique items once renderer repeats are accounted for), 
the corresponding simple correlations are directionally consistent but do not individually reach significance with Envelopment ($r = -0.213$, $p = 0.295$) and Timbral Balance ($r = -0.176$, $p = 0.383$).
This supports LMMs computed on an individual basis, rather than the aggregated correlation, 
as the more appropriate test for the SASE-rating relationship.

To further investigate whether SASE also moderates the perceptual shift caused by renderer choice itself, 
the dataset was divided into high-SASE and low-SASE categories to evaluate the perceptual shift between $OBR_{Direct}$ and $OBR_{Ambient}$.
Descriptive analysis highlights a notable difference: for spatially simple (i.e., low-SASE) content, Voice Quality decreased by 14.95 points when transitioning from Direct to Ambient.
Conversely, for spatially rich (i.e., high-SASE) content, the same renderer change resulted in a Voice Quality decrease of only 0.64 points.

A complementary item-level analysis correlated SASE with the standard deviation of renderer-mean ratings 
for each item, providing a measure of rating variability across renderers.
Higher SASE was associated with lower cross-renderer variability for Envelopment ($\rho_S = -0.900$, $p = 0.037$) 
and Externalisation ($\rho_S = -0.900$, $p = 0.037$), 
with similar negative trends for OLE ($\rho_S = -0.800$, $p = 0.104$) and Voice Quality ($\rho_S = -0.800$, $p = 0.200$).
No such relationship was observed for Timbral Balance ($\rho_S = -0.300$, $p = 0.624$), 
summarised alongside the other attributes in Table~\ref{tab:sase_variability}.

\begin{table}[b!]
    \centering
    \caption{Spearman correlation between SASE and the standard deviation of renderer mean ratings across the five renderers.}
    \label{tab:sase_variability}
    \begin{tabular}{lcc}
    \toprule
        Attribute & $\rho_S$ & $p$ \\
    \colrule
        Envelopment & $-0.900$ & $0.037$ \\
        Externalisation & $-0.900$ & $0.037$ \\
        OLE & $-0.800$ & $0.104$ \\
        Voice Quality & $-0.800$ & $0.200$ \\
        Timbral Balance & $-0.300$ & $0.624$ \\
    \botrule
    \end{tabular}
\end{table}

\section{Discussion}

This study introduces and follows a proposed methodology for the perceptual evaluation of binaural rendering, specifically within the context of channel-based audio content. 
It details the iterative development of Eclipsa Audio binaural renderer (OBR) relative to the state-of-the-art. 
An evaluation framework was established via a pilot study, wherein rendering differences were investigated using objective metrics, reported in~\cite{sochaczewska2025}, 
alongside subjective Overall Listening Experience (OLE) ratings. Qualitative analysis of the pilot data informed the tuning of OBR and highlighted critical perceptual dimensions. 
This optimisation phase revealed that there is no perceptual benefit in using higher than 3-rd order ambisonic (3OA) for rendering channel-based content using OBR, and in fact, in case of one audio example the $3^{\text{rd}}$-order was preferred over $7^{\text{th}}$-order. This finding may suggests that the inherent spectral smoothing of lower-order 
processing may improve perceptual robustness by masking timbral artifacts associated with non-individualised HRTFs. Building on these insights, the main study benchmarked the optimised OBR against 
three external renderers, selected from the pilot study based on highest OLE scores. 

To complement these subjective findings, this study also presents an entropy- and coherence-based objective analysis methodology, 
comprised of Energy Entropy (EE), Spectral Entropy (SE), Spherical Acoustic Spatial Entropy (SASE), and Interaural Coherence (IC) 
for characterising renderer behaviour. 
Of these, SE proved the most consistent predictor of perceptual quality, tracking Timbral Balance across all ten renderer-pair comparisons, 
while IC distinguished the OBR profiles from the three benchmarked renderers largely independently of whether reverberation was present.

Potential familiarity bias was not explicitly controlled in this study. It is reasonable to assume that expert participants possessed prior exposure to the commercial renderers or their underlying HRTFs. Deviations from such reference conditions often result in lower initial preference ratings, a bias known to diminish with exposure and training ~\cite{friedrich2025adaptation}. Future work could isolate this variable via a parametric study focused on long-term adaptation. 
The integration of pilot feedback, alongside the tuning processes detailed in \Cref{sec:informed-tuning}, yielded a measurable improvement 
in the overall listening experience. In the pilot study, $OBR_{v1}$ was rated significantly lower than the reference systems. 
Conversely, in the follow-up study, the optimised $OBR_{Ambient}$ profile performed significantly better than $Renderer_A$. 
Furthermore, comparisons against $Renderer_C$ and $Renderer_D$ shifted from a significant deficit in the pilot to statistical parity 
(no significant difference) in this iteration. While $OBR_{v2}$ currently employs a generalised ("non-individualised") processing approach, 
the introduction of selectable rendering profiles offers a mechanism to further capitalise on content creator's needs, 
particularly by addressing the emerging preference on speech rendering via \textit{Voice Quality} ratings. 

The objective analysis substantiates this mechanism: SE ranked $OBR_{Direct}$ as the most spectrally conservative of the evaluated 
renderers and tracked \textit{Timbral Balance} across all ten renderer pairings, while the perceptual cost of introducing reverberation proved strongly content-dependent. The transition from $OBR_{Direct}$ to $OBR_{Ambient}$ reduced \textit{Voice Quality} by 14.95 points 
for spatially simple material, but by only 0.64 points for spatially rich material. More broadly, the observation from perceptual results 
supported by SASE, related to sparse content being more sensitive to renderer choice, and helping to predict \textit{OLE} and 
\textit{Timbral Balance} beyond what renderer choice alone explains, should be a subject to validation on a larger, item set.

\section{Limitations and Future Work}
The authors acknowledge the multidimensional aspects of binaural rendering and associated confounding variables that influence perception 
and preference. One example of such a variable is demonstrated by IC, which distinguishes the benchmarked renderers from OBR while 
showing no significant difference between the two OBR profiles despite their differing reverberation, and whose relationship with 
\textit{Externalisation} reversed between the item-level and within-item analyses. 
Further work is needed in this realm, with focus on translation between speaker playback systems, virtual room divergence problem, 
across different content types and formats, both channel- and scene-based. The observed association between source spatial complexity 
and cross-renderer consistency further suggests that future stimuli should span a controlled range of spatial complexity. 
Taken together, the SASE results and the perceptual ratings indicate that spatially rich content is rendered more consistently across implementations and is less affected 
by added reverberation, whereas simpler content is more sensitive to renderer choice and therefore benefits most from content-adaptive rendering.
These results warrant further validation in future on a larger, more diverse item set. 
Nevertheless, the presented findings suggest that optimal spatial rendering may benefit from selecting renderer profiles according to content characteristics.
More extensive investigation into influence of the Ambisonic order is also planned, potentially exploring other measured and synthetic HRTFs. 

\section{ACKNOWLEDGMENT}
The authors would like to thank the participants for taking part in the study. The research is funded by Google. This work was supported by CoSTAR (Convergent Screen Technologies and Performance in Realtime) Live Lab, funded by the Arts and Humanities Research Council, grant reference AH/Y001079/1.  

\bibliography{jaes.bib}
\bibliographystyle{JAES}

\clearpage 

 \biography{Katarzyna Sochaczewska}{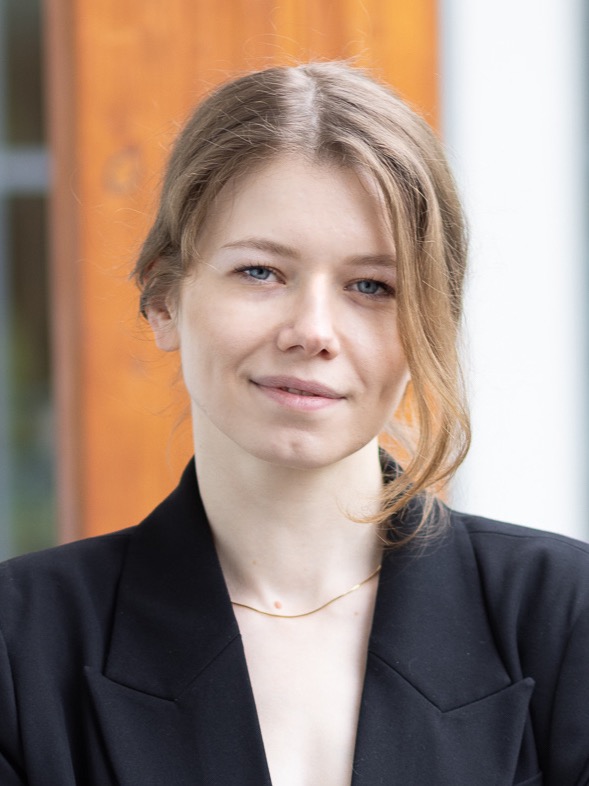}{Katarzyna Sochaczewska received her Ph.D. from AGH University of Science and Technology, Kraków, Poland, where her research addressed auditory perception within Ambisonic technology. Her research interests include multichannel and binaural rendering, auditory localisation, and perceptual evaluation methodologies. She is currently a Research Associate at the AudioLab, University of York, York, UK, exploring the perceptual and cognitive aspects of spatial audio reproduction. She contributes to the perceptual evaluation and development of the Eclipsa Audio ecosystem, with particular focus on the Open Binaural Renderer. Alongside her academic work she is an active immersive music producer and mixer. She co-founded the ECHO Project, an open-access initiative for immersive orchestral recording comprising an extensive database of high-quality multi-microphone orchestral recordings.}
 \biography{Tomasz Rudzki}{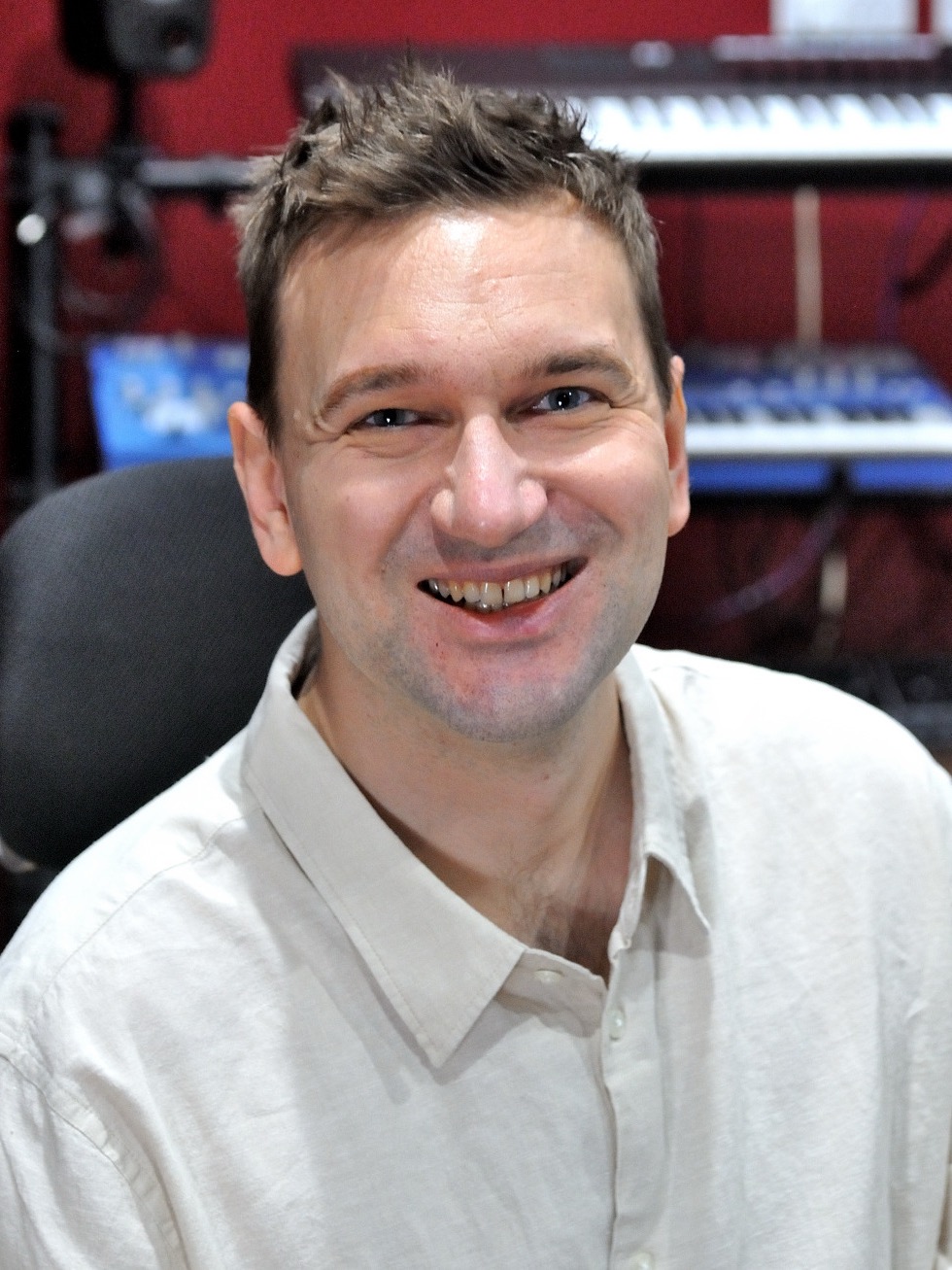}{Tomasz Rudzki received his BSc and MSc degrees in Telecommunications from the Warsaw University of Technology in 2009 and 2014, respectively, and his PhD in Electronic Engineering from the University of York in 2023, supervised by Prof. Gavin Kearney. From 2008 to 2017 he was associated with the Musical Acoustics Laboratory at the Fryderyk Chopin University of Music in Warsaw. He has worked as a sound engineer, as an acoustic consultant on concert halls and recording studios, and as a founder of immersive audio start-ups. In 2021 he was a Research Scientist Intern in the Meta Reality Labs Audio Research Team. He is a co-founder of Sonic Arx, an immersive audio consultancy, and remains a Research Associate at the AudioLab, University of York. His research covers signal processing for immersive audio, including binaural audio and HRTF personalisation, and perceptual evaluation of spatial audio codecs.}
 \biography{Luca Resti}{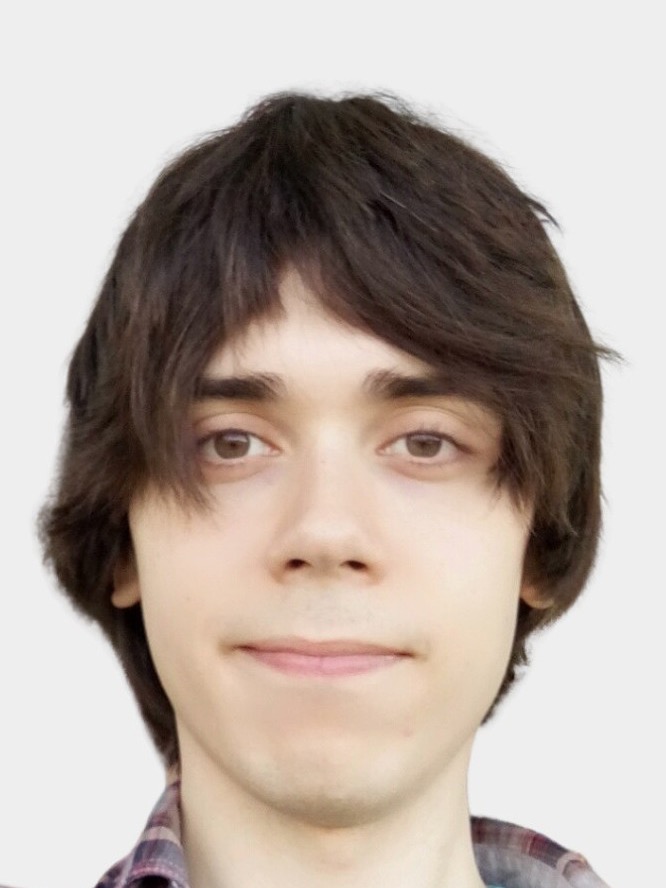}{Luca Resti is a PhD candidate at the University of York, UK. His research, conducted in collaboration with Electronic Arts (EA) SEED, aims to develop novel objective audio-visual signal quality assessment methodologies to support the quality assurance process for developers of interactive multimedia applications. Luca obtained his BSc in Engineering of Computing Systems at Politecnico di Milano, Italy, and his MSc in Information and Communications Engineering at FAU Erlangen-Nürnberg, Germany. Luca was previously a research associate at the Fraunhofer Institute for Integrated Circuits IIS, where he worked on the development of the next-generation MPEG-H audio format, and researched the application of intelligibility metrics for predicting preferred speech-to-background loudness differences in source-separated audio.}
 \biography{Jan Skoglund}{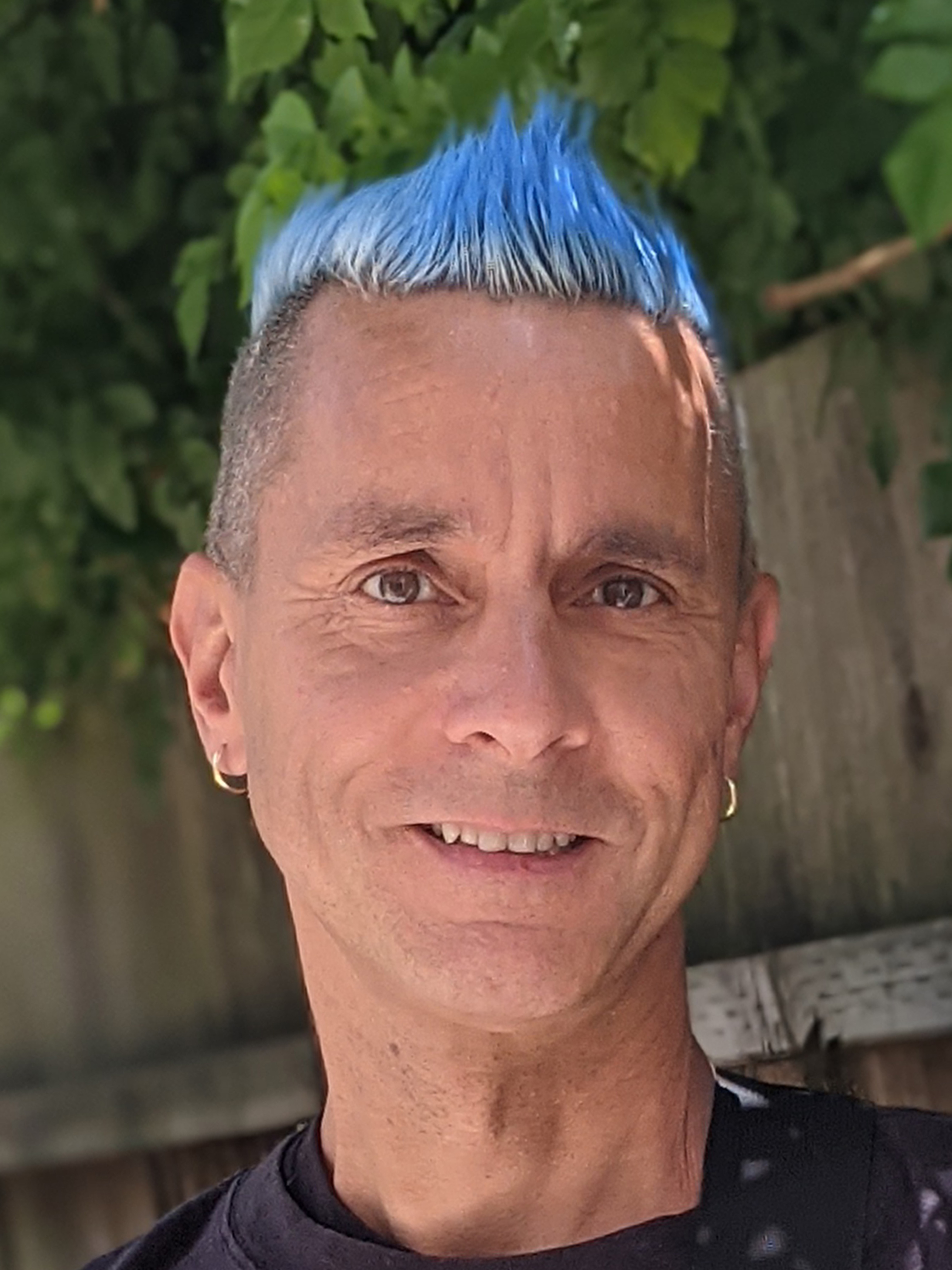}{Jan Skoglund leads a team at Google in San Francisco, CA, developing speech and audio signal processing components for capture, real-time communication, storage, and rendering. These components have been deployed in Google software products such as Meet and hardware products such as Chromebooks. After receiving his Ph.D. degree at Chalmers University of Technology in Sweden, 1998, he worked on low bit rate speech coding at AT\&T Labs-Research, Florham Park, NJ. He was with Global IP Solutions (GIPS), San Francisco, CA, from 2000 to 2011 working on speech and audio processing, such as compression, enhancement, and echo cancellation, tailored for packet-switched networks. GIPS' audio and video technology was found in many deployments by, e.g., IBM, Google, Yahoo, WebEx, Skype, and Samsung, and was open-sourced as WebRTC after a 2011 acquisition by Google. Since then he has been a part of Chrome at Google.}
 \biography{Felicia Lim}{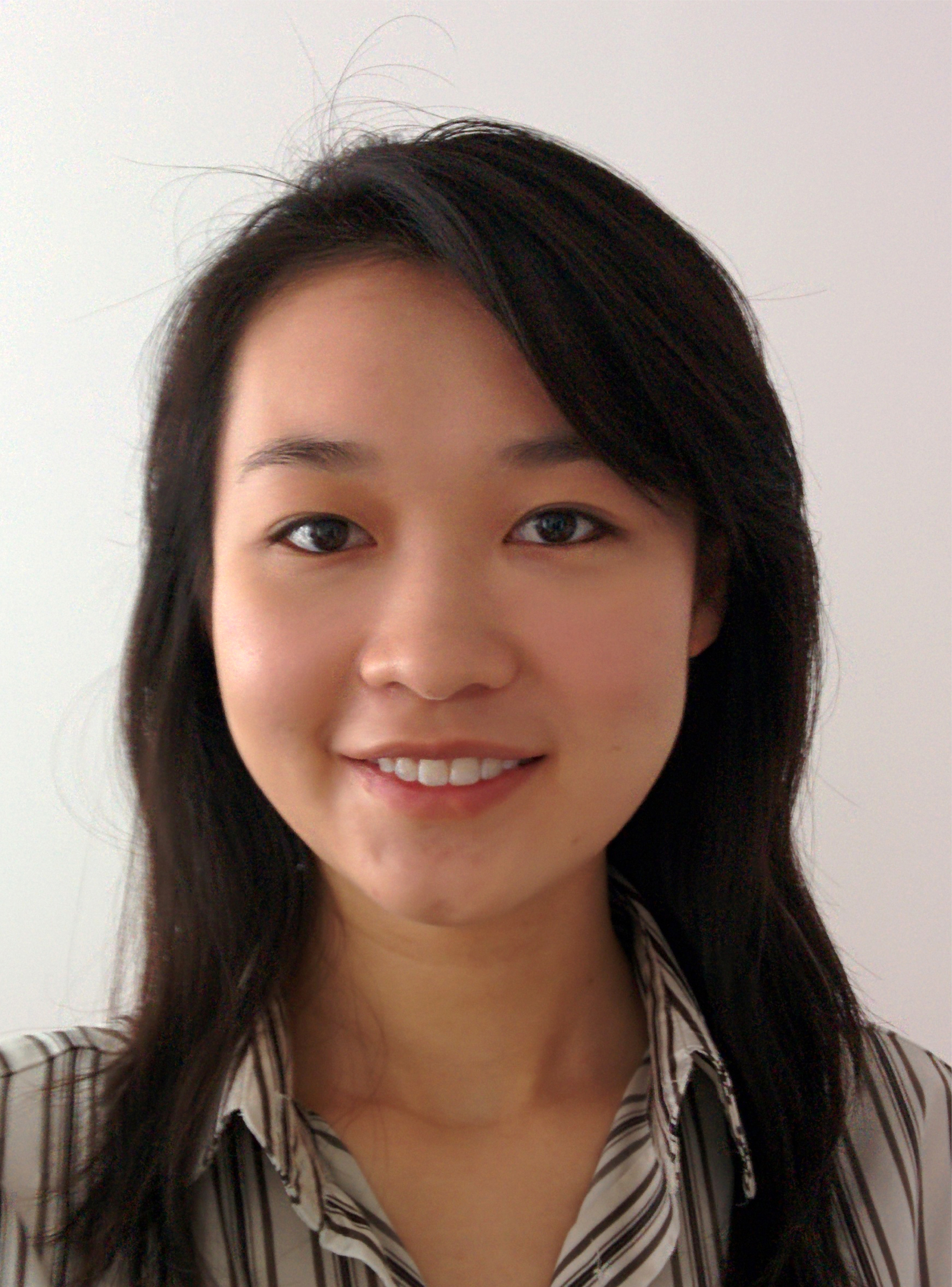}{Felicia Lim leads the technical development of Eclipsa Audio on the Chrome Open Media team at Google, focusing on immersive audio technology and algorithms. She received a Ph.D. in Electrical and Electronic Engineering from Imperial College London in 2016. She is a co-author of the Alliance for Open Media (AOM) immersive audio and rendering specifications. Her research interests include spatial audio rendering, speech and audio coding, speech enhancement, and source separation.}
 \biography{Jani Huoponen}{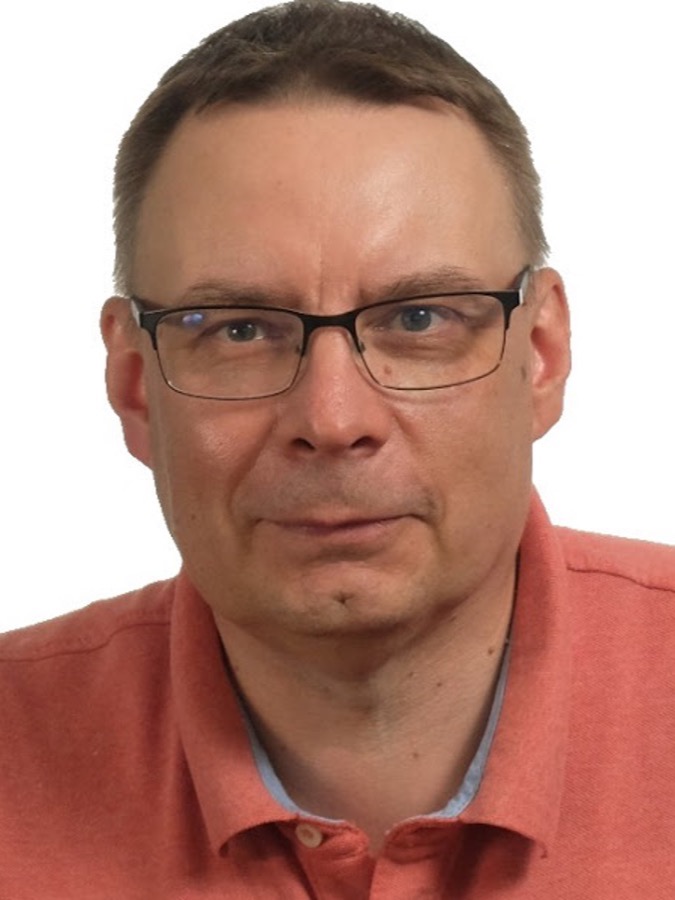}{With 25+ years of media industry product development, Jani Huoponen is a seasoned expert in
developing cutting-edge audio and video technologies for consumer devices and streaming systems. Joining Google in 2010, he's served as a product manager across key multimedia initiatives within Chrome, YouTube, and Stadia. Currently, Jani is the product lead for Eclipsa Audio on the Chrome Open Media team, driving significant advancements in immersive audio technology.}
 \biography{Gavin Kearney}{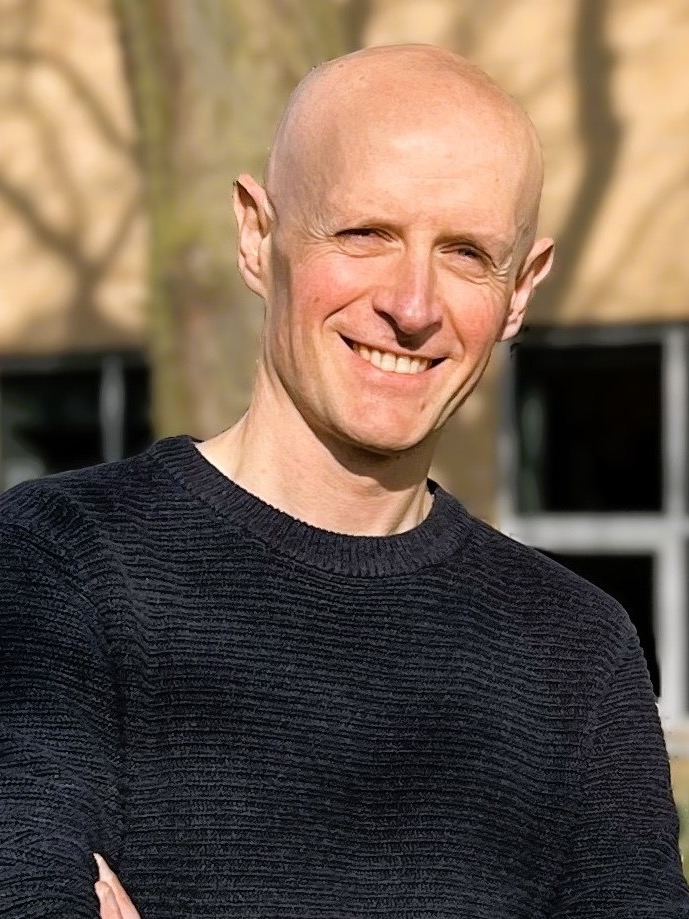}{Gavin Kearney is Professor of Audio Engineering at the AudioLab, University of York. He is also Co-Director of CoSTAR Live Lab, based at Production Park in West Yorkshire. His research spans binaural rendering, Ambisonics, and immersive audio systems, with applied work in networked music performance, enhanced audio description for visually impaired audiences, and XR/virtual production. He and his team contribute to open audio standards development through the Alliance for Open Media (AOM). He supervises postgraduate research and leads knowledge exchange activity connecting academic spatial audio research with industry and creative practice.}

\end{document}